\documentclass[aps,prd,reprint,nofootinbib]{revtex4-2}
\usepackage{graphicx}
\usepackage{amsmath}
\usepackage{url}
\usepackage[hidelinks,bookmarksnumbered=true,pdfauthor={Takashi Iida},pdftitle={Electron neutrinos from a nearby supernova: Spectral reconstruction and mass ordering sensitivity with a ton-scale GAGG detector}]{hyperref}
\newcommand{\nue}{\ensuremath{\nu_e}}
\newcommand{\gd}[1]{\ensuremath{^{#1}\mathrm{Gd}}}
\begin{document}
\title{Electron neutrinos from a nearby supernova: Spectral reconstruction and mass ordering sensitivity with a ton-scale GAGG detector}
\author{Takashi Iida}
\affiliation{University of Tsukuba, Tsukuba, Ibaraki 305-8571, Japan}
\begin{abstract}
Charged-current absorption on gadolinium offers a way to observe the
electron-neutrino component of a nearby core-collapse supernova.
We simulate the prompt energy response of an array of gadolinium
gallium aluminum garnet (GAGG) crystals and study two observables
at a benchmark distance of 168~pc. For a $20\,M_\odot$ Nakazato
model and adiabatic flavor conversion, 1~t of GAGG yields 419
selected signal events for normal mass ordering and 378 for
inverted ordering over the full emission history.
The approximate PIKACHU-based steady background is 0.067 event
per ton in the first 100~ms above 3~MeV.
In signal-only Poisson simulations, the larger of the two
root-mean-square errors on the mean incident energy over 5--80~MeV
is 0.60~MeV at 1~t and 0.22~MeV at 10~t. At 10~t it rises to
0.80~MeV when an illustrative energy-dependent cross-section
distortion is injected and the nominal response is used for unfolding.
For the first 100~ms we compare the joint time and energy distributions
from the Nakazato, Fornax, and Kato models, allowing the signal
normalization to float. With no external timing constraint, the
minimum fraction of simulated experiments favoring the correct
ordering is 69.1\% at 1~t, 92.2\% at 5~t, and 98.7\% at 10~t
over the tested models, orderings, and cross-section tilts.
These fractions describe discrimination within the specified template
set and observation window.
\end{abstract}
\maketitle
\raggedbottom

\section{Introduction}\label{sec:intro}

The electron-neutrino signal from a nearby core-collapse
supernova carries different information at different stages
of the explosion. During the first few tens of milliseconds
after core bounce, the prominence of the neutronization burst
depends strongly on flavor conversion in the star~\cite{burst,dighe}.
Over the subsequent seconds, the much larger event sample
offers an opportunity to measure the energy distribution of
the electron neutrinos that reach Earth. Both measurements
require a detection channel sensitive to \nue{} at energies
of a few tens of MeV and below.

As the shock dissociates heavy nuclei, electron capture on
the liberated protons produces a burst of \nue{} emission
when the shock reaches layers transparent to neutrinos.
For adiabatic flavor conversion in the stellar envelope,
neglecting neutrino self-interactions and Earth matter effects,
the \nue{} survival probability is approximately $|U_{e3}|^2$
for normal mass ordering (NO) and $|U_{e2}|^2$ for inverted
mass ordering (IO), where $U$ is the lepton mixing
matrix~\cite{dighe}. The burst is therefore more strongly
suppressed in NO~\cite{wallace}. As the emission of muon and tau neutrinos
increases, their conversion into \nue{} can reduce or even
reverse the difference between the two event rates. The
time dependence of the signal can thus distinguish the
orderings even when the integrated counts are similar.

The energy distribution poses a different question. How
well can the mean energy and width of the incident \nue{}
spectrum be inferred from the measured event energies?
A commonly used parametrization describes a supernova
neutrino spectrum by its mean energy and a pinching
parameter $\alpha$~\cite{alphafit}. At fixed mean energy,
a larger $\alpha$ corresponds to a narrower spectrum.
The fluence at Earth combines contributions from different
flavors and from stages of the explosion with different
spectral shapes. A single fit to this time-integrated
fluence may therefore yield effective parameters that
differ from those inferred directly from its moments.

In water Cherenkov and organic liquid scintillator detectors,
the dominant inverse beta decay channel probes electron
antineutrinos~\cite{review}. Charged-current (CC) absorption
on argon in the Deep Underground Neutrino Experiment provides
direct access to the \nue{} signal~\cite{dune}. For a collapse
within a few hundred parsecs, we investigate the use of
gadolinium as a complementary \nue{} target.

Divari studied CC absorption on even- and odd-mass
gadolinium isotopes in the context of Gd-loaded water
Cherenkov detectors~\cite{even,odd}. A crystal containing
Gd as a major constituent offers a different way to exploit
the same reactions. Gadolinium accounts for about
half the mass of cerium-doped gadolinium gallium aluminum
garnet ($\mathrm{Gd_3Ga_3Al_2O_{12}:Ce}$, hereafter GAGG).
The PIKACHU project has developed high-purity GAGG crystals
to search for double beta decay of \gd{160}~\cite{pikachu,pikachuphase1}.
In a supernova observation, these crystals would serve as
both the target for $\nu_e+{}^A\mathrm{Gd}\to
e^-+{}^A\mathrm{Tb}^{*}$ and the scintillator that records
energy deposited by the electron and nuclear de-excitation
products.

The CC cross section increases with neutrino energy, giving
the high-energy tail of the fluence disproportionate weight
in the interaction spectrum. Conversely, neutron emission
and the escape of de-excitation photons can move events
to lower deposited energies. Both effects enter the
relation between the measured energy distribution and the
incident spectrum. They also affect the relative contributions
of the different emission phases to the selected sample.

We consider a source at 168~pc, a distance motivated by one
estimate for Betelgeuse~\cite{joyce}. Our aim is to determine
which features of the incident signal survive the nuclear and
detector response. We first unfold the time-integrated fluence
without requiring a particular spectral shape. We then ask whether
the early signal can distinguish the two orderings when neither
its normalization nor the emission model is known. We test both measurements against changes in the
energy dependence of the Gd absorption cross section.

\section{Supernova neutrino signal}
\label{sec:flux}

\subsection{Emission models and time conventions}
\label{sec:models}

We use three public calculations with the same nominal
initial mass of $20\,M_\odot$. They provide time-resolved spectra
through the first 100~ms, including the additional time ranges
needed to shift the templates. Matching the initial mass leaves
differences in stellar structure and transport, so the comparison
does not isolate any one source of model dependence. The distance
sets the fluence scale. We do not identify any of the progenitors
with Betelgeuse.

The Nakazato model~\cite{nakazato} has metallicity $Z=0.02$.
For the burst and early signal we use the radiation hydrodynamics
spectra in 20 energy bins. For the full signal we use the model
with a shock revival time of 200~ms, which joins the hydrodynamic
calculation to protoneutron star cooling. Its native time range
is $-0.05$ to 20~s. This longer record also defines our benchmark
for spectral reconstruction. We make no extrapolation of the other
two models to 20~s.

For Fornax we use the angle-averaged, long-duration axisymmetric
calculation~\cite{fornax,fornax2d,fornaxdata}. We divide the
energy luminosity in each of its 12 groups by the group-center
energy and divide the combined heavy-lepton luminosity by four.
The Fornax group-center energy $E_c$ is the geometric mean
of the lower and upper group edges. From the tabulated width
$w$ we recover the edges as
$E_{\pm}=(\sqrt{4E_c^2+w^2}\pm w)/2$.
The adjacent edges agree to numerical precision. We use
these boundaries in the overlap-based energy remapping
described in Sec.~\ref{sec:cc}.
For the Kato calculation we use the HOSHI progenitor and the
number spectra sampled every 0.05~MeV~\cite{kato,katodata}.
The heavy-lepton spectrum is already the average per species.

The public tables differ in their treatment of the propagation
time to the radius at which the flux is recorded. For the early
signal we use
\begin{equation}
 t=t_{\rm tab}-d_m,\quad d_m=
 \begin{cases}
 R_m/c & \text{Nakazato, Fornax},\\
 0 & \text{Kato}.
 \end{cases}
 \label{eq:clock}
\end{equation}
Here $m$ labels the emission model. The Nakazato extraction
radius is approximately 8000~km and depends on the run.
We adopt this representative value. The Fornax spectra are
tabulated at 10\,000~km. The Kato times already include the
propagation correction~\cite{kato}. These conventions were
checked with the model authors. The subtraction places the
time coordinate relative to a signal emitted at bounce and
traveling at $c$, up to the common travel time to Earth.
It preserves differences in the emergence of the burst.
We neglect mass-dependent flight times. The integral over a
complete record is invariant under a constant translation.

\begin{figure*}[t]
\centering
\includegraphics[width=\textwidth]{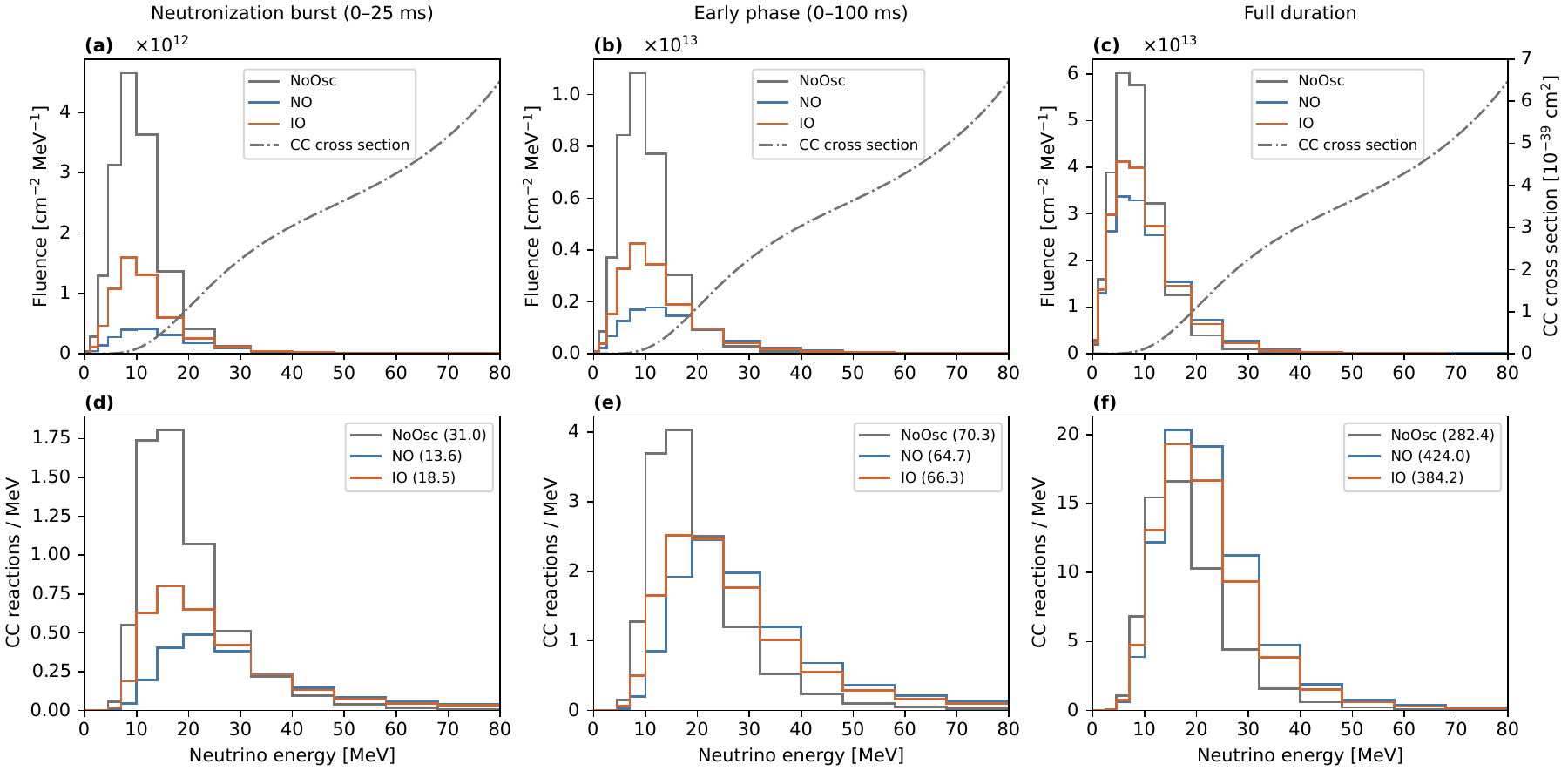}
\caption{Supernova electron neutrinos at Earth and their
charged-current interactions in GAGG for the Nakazato
$20\,M_\odot$ model at 168~pc.
Panels (a)--(c) show the differential fluence for 0--25~ms,
0--100~ms in corrected time, and the full emission history,
respectively. The dash-dotted curve in each panel shows the
charged-current cross section per natural Gd nucleus, read
against the common scale on the right.
Panels (d)--(f) show the corresponding interaction spectra
in 1~t of GAGG as functions of incident neutrino energy.
Gray, blue, and orange histograms denote no flavor conversion
(NoOsc), normal ordering (NO), and inverted ordering (IO),
respectively. Numbers in parentheses are the expected numbers
of interactions integrated up to 80~MeV before detector
response and event selection.}
\label{fig:fluence}
\end{figure*}

\subsection{Flavor conversion and fluence at Earth}
\label{sec:conversion}

Let $q_\alpha(E_\nu,t)$ denote the number of neutrinos of
flavor $\alpha$ emitted per unit energy and time. For isotropic
emission, the differential fluence at distance $D$ in a time
window $W$ in the absence of flavor conversion is
\begin{equation}
 F_\alpha^0(E_\nu;W)=
 \frac{1}{4\pi D^2}\int_W q_\alpha(E_\nu,t)\,dt .
 \label{eq:unosc}
\end{equation}
We take the emitted $\nu_\mu$ and $\nu_\tau$ spectra to be
equal and denote the fluence of either species by $F_x^0$.
The electron-neutrino fluence at Earth is then
\begin{equation}
 F_e=p F_e^0+(1-p)F_x^0 ,
 \label{eq:fluence}
\end{equation}
where all fluences refer to the same energy and time window.

We assume adiabatic Mikheyev--Smirnov--Wolfenstein conversion
in the stellar envelope and neglect collective flavor
conversion and Earth matter effects~\cite{dighe,burst}.
In this approximation the survival probability $p$ is
independent of energy and time. Using the ordering-dependent best-fit angles from NuFIT 5.0 including Super-Kamiokande atmospheric data~\cite{nufit,nufitdata}, we obtain
\begin{eqnarray}
 p_{\rm NO}&=&|U_{e3}|^2=\sin^2\theta_{13}
 =0.022206 ,\nonumber\\
 p_{\rm IO}&=&|U_{e2}|^2=\sin^2\theta_{12}\cos^2\theta_{13}
 =0.297038 .
 \label{eq:prob}
\end{eqnarray}
The case $p=1$ (NoOsc) serves as a reference without
flavor conversion. Equation~(\ref{eq:fluence}) gives
\begin{equation}
 F_e^{\rm IO}-F_e^{\rm NO}
 =(p_{\rm IO}-p_{\rm NO})(F_e^0-F_x^0).
 \label{eq:contrast}
\end{equation}
The difference between the two orderings thus changes sign
where the emitted electron and non-electron neutrino spectra
cross. The contribution of either side of this crossing to
the event count depends on the energy dependence of the
absorption cross section.

\subsection{Charged-current interactions on gadolinium}
\label{sec:cc}

We consider inclusive charged-current (CC) absorption,
\begin{equation}
 \nu_e+{}^{A}{\rm Gd}\longrightarrow e^-+{}^{A}{\rm Tb}^{*},
 \label{eq:gdcc}
\end{equation}
where the final nuclear states are summed over in calculating
the interaction rate. The cross sections are taken from the calculations
of Divari for the even- and odd-mass Gd isotopes~\cite{even,odd}.
For isotope number fractions $f_A$ the natural-target
approximation is
\begin{equation}
 \sigma_{\rm nat}(E_\nu)\simeq
 \sum_{A\in{\cal I}} f_A\,\sigma_A(E_\nu),
 \label{eq:nat}
\end{equation}
where $\mathcal I=\{155,156,157,158,160\}$ with fractions
0.1480, 0.2047, 0.1560, 0.2484, and 0.2186, respectively,
as used in our numerical calculations.
These fractions agree with the NIST tabulation~\cite{nistgd}
except for \gd{157}, for which the tabulated value is 0.1565.
Replacing 0.1560 with 0.1565 changes the isotope-weighted
cross-section sum by less than 0.1\% over the energy range
considered and the even-isotope response weight
[Eq.~(\ref{eq:mixresponse})] by less than 0.05 percentage points.
We use the combined cross-section curve for the inclusive
rate and the separately tabulated isotope contributions for
the response weights. Above 5~MeV the combined curve differs
from the weighted sum by at most 2.2\% on the tabulation
grid. We do not assign separate contributions to \gd{152}
or \gd{154}.

For a crystal mass $M$, the number of target nuclei follows
from the stoichiometry of $\mathrm{Gd_3Ga_3Al_2O_{12}}$.
Neglecting the small Ce concentration, we obtain
\begin{equation}
 N_{\rm Gd}=\frac{3 M N_{\rm A}}{\mathcal{M}_{\rm GAGG}}
 \simeq 1.95\times10^{27}\left(\frac{M}{1~{\rm t}}\right),
 \label{eq:targets}
\end{equation}
where $N_{\rm A}$ is the Avogadro constant and
$\mathcal{M}_{\rm GAGG}$ is the molar mass of GAGG.
The expected interaction spectrum is
\begin{equation}
 \frac{dN_{\rm CC}}{dE_\nu}(W)
 =N_{\rm Gd}\,\sigma_{\rm nat}(E_\nu)\,F_e(E_\nu;W).
 \label{eq:ccyield}
\end{equation}
We evaluate Eq.~(\ref{eq:ccyield}) on a grid of 0.1~MeV
bins from 0 to 80~MeV. For grouped spectra we distribute
the number in each original bin in proportion to its overlap
with the finer grid. For Kato we set negative spectral
samples to zero and integrate the piecewise linear spectrum
over each fine bin. The removed component gives zero selected
events at the precision of the nominal calculation. We interpolate the cross section
linearly to the bin centers and integrate rates linearly between
successive time samples, including partial intervals at window
edges. Yields scale as $(M/M_0)(D_0/D)^2$, with $M_0=1$~t
and $D_0=168$~pc.

The first 25~ms of the Nakazato model give 13.6 interactions
for NO and 18.5 for IO, compared with 31.0 without conversion
[Fig.~\ref{fig:fluence}(d)]. Extending the window to 100~ms
raises the expectations to 64.7 and 66.3, respectively, but
reduces their difference from 4.9 to 1.6. The ordering of the
yields reverses over the full signal. The published integrated
spectrum gives 424.0 interactions for NO and 384.2 for IO,
compared with 282.4 without conversion. Direct integration of
the time series used below reproduces the NO and IO yields
to within 0.1 event. The high-energy part of the spectrum,
where the NO fluence exceeds the IO fluence, receives greater
weight from the CC cross section. The near equality of the
100~ms totals thus conceals time and energy regions with
opposite ordering preferences.

\begin{figure*}[t]
\centering
\includegraphics[width=.84\textwidth]{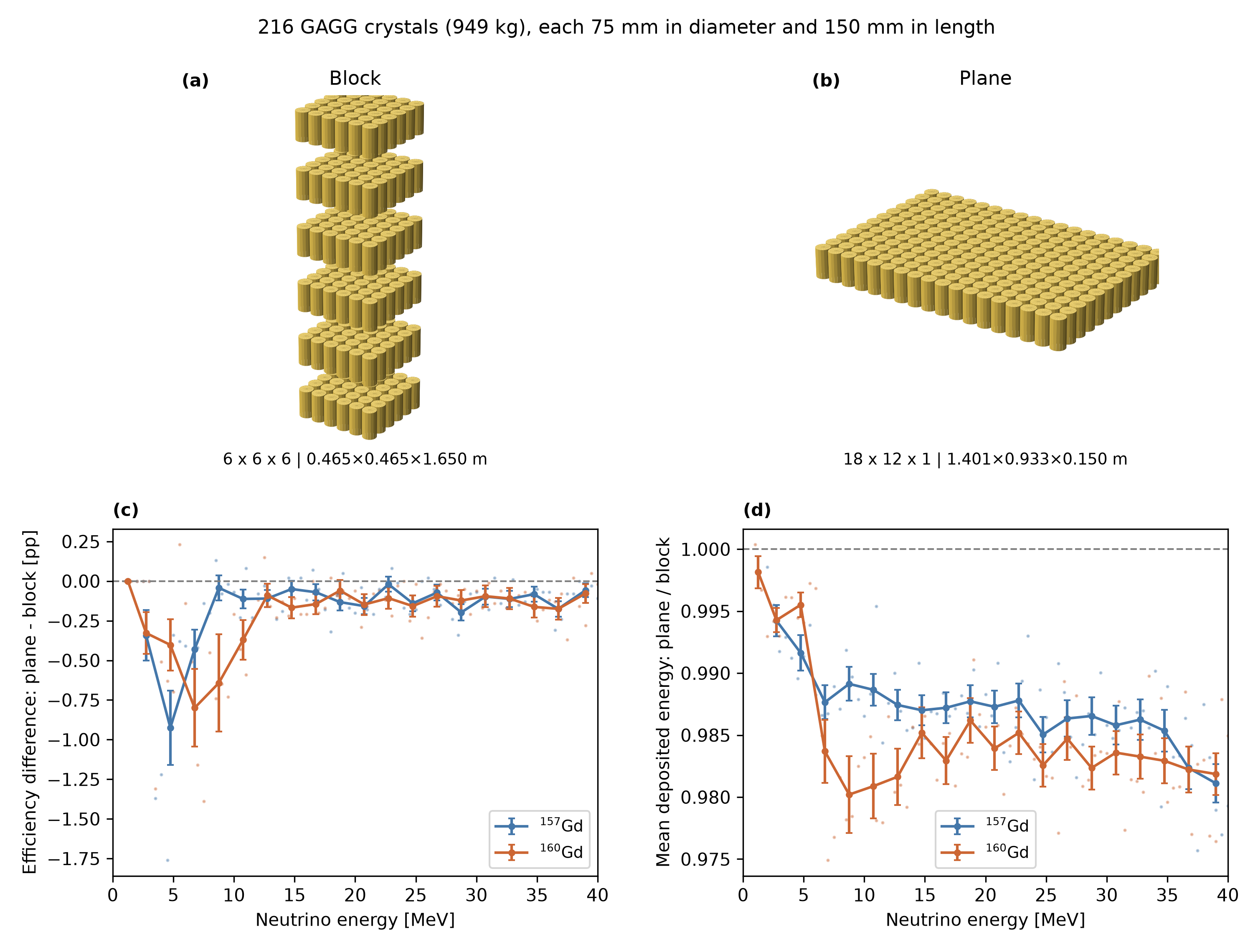}
\caption{Dependence of the simulated response on the arrangement
of 216 identical GAGG crystals. (a) Six layers of $6\times6$
crystals (block). (b) A single layer of $18\times12$ crystals
(plane). (c) Selection efficiency of the plane minus that of
the block, in percentage points. (d) Ratio of the mean
deposited energy in the plane to that in the block.
Faint points show individual incident energies. Connected
points combine events in 2~MeV intervals, with statistical
errors propagated assuming independent samples for the two
geometries. Horizontal dashed lines indicate equal responses.}
\label{fig:geometry}
\end{figure*}

\section{Response of the GAGG array}
\label{sec:response}

\subsection{Nuclear de-excitation and particle transport}
\label{sec:transport}

The inclusive cross section in Eq.~(\ref{eq:ccyield}) fixes
the number of interactions at a given neutrino energy.
Predicting the energy deposited in the array also requires
the partition of energy between the outgoing electron and the
excited Tb nucleus. The latter can emit photons or, above
the neutron separation energy, neutrons that may escape the
array or deposit energy outside the integration window.

We use \gd{157} and \gd{160} as representative targets for
the detector responses of odd- and even-mass Gd isotopes,
respectively. This approximation is applied to the final
states of the reaction. We retain the energy-dependent
contributions of the two isotope groups to the natural Gd
interaction rate.

For each representative isotope we construct an approximate
distribution of daughter excitation energies at fixed $E_\nu$.
The inputs are the inclusive cross sections and the cumulative
flux-averaged curves in Fig.~3(d) of Ref.~\cite{odd} and
Fig.~3(a) of Ref.~\cite{even} for \gd{157} and \gd{160},
respectively. The latter constrain an energy average and do
not specify the final state at each $E_\nu$.

We construct a matrix with rows indexed by incident energy
and columns by the energy variable $\omega$ of the cumulative
curves. We initialize the allowed entries with the electron
phase-space factor $p_e E_e$ times a Coulomb correction,
using $E_e=E_\nu-\omega$ for the seed and keeping cells with
$E_e\leq m_e$ empty. The target row sums are proportional
to $\sigma_A(E_\nu) f_{\rm ref}(E_\nu)\Delta E_\nu$, where
$f_{\rm ref}\propto E_\nu^\alpha
\exp[-(1+\alpha)E_\nu/\bar E]$ with $\bar E=9.5$~MeV and
$\alpha=2.5$. Differences of the cumulative curve give the
target column sums. We normalize each set of targets to
unity and alternately rescale rows and columns using iterative
proportional fitting~\cite{ipf} to reproduce both distributions. Thus the cumulative curve constrains
only the relative feeding, even when its endpoint differs
from the integral of the inclusive curve.

\begin{figure*}[t]
\centering
\includegraphics[width=.84\textwidth]{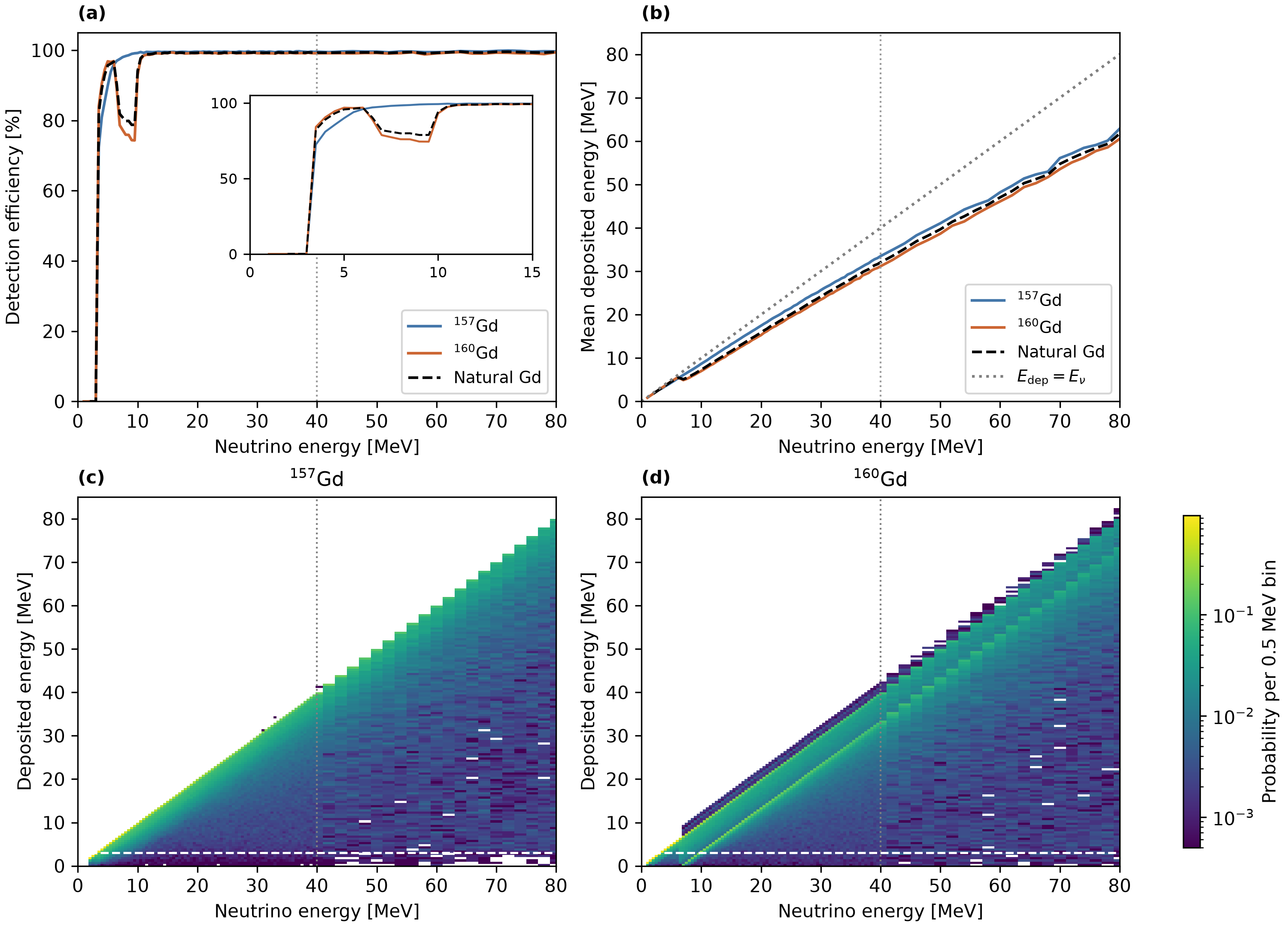}
\caption{Simulated response of the six-layer GAGG array to
electron-neutrino absorption. (a) Fraction of interactions
with $E_{\rm dep}>3$~MeV. The inset expands the region below
15~MeV. (b) Mean deposited energy before the event selection.
The dotted diagonal indicates $E_{\rm dep}=E_\nu$. In (a)
and (b), the black dashed curve gives the response for natural
Gd obtained with the energy-dependent weights in
Eq.~(\ref{eq:mixresponse}). (c),(d) Conditional distributions
of $E_{\rm dep}$ for \gd{157} and \gd{160}, respectively.
The color scale gives the probability per 0.5~MeV bin at
fixed $E_\nu$. White dashed lines indicate the event threshold.
The vertical dotted lines mark the energy above which the
excitation distribution is held fixed at its 40~MeV form.}
\label{fig:response}
\end{figure*}

We normalize each row to obtain conditional probabilities
and group the result into 1~MeV intervals. In generating final
states we approximate the excitation energy $E_x$ by $\omega$
and sample uniformly within the kinematically allowed part
of the chosen interval. Energy transfer and excitation energy
can differ by the nuclear mass difference and recoil. The
identification is an approximation in mapping the published
curves to a decay simulation. The reference spectrum used
to construct the matrix places no constraint on the incident
fluence in the subsequent fits.

The nuclear decay routines of
\textsc{marley} version 2.1.0~\cite{marley,marleydecay} simulate
de-excitation of the resulting $^{157}\mathrm{Tb}^{*}$ or
$^{160}\mathrm{Tb}^{*}$ nucleus. The atomic masses used in the
reaction kinematics and nuclear de-excitation are taken from
AME2012~\cite{AME2012}, as implemented in the MARLEY mass table.
We pass the primary electron
and the de-excitation products, including photons and emitted
neutrons, to \textsc{Geant4}~\cite{geant4,geant4recent} as a single event.
The interaction vertex is sampled uniformly throughout the
active crystal volume. Particle transport is simulated with
\textsc{Geant4} version 11.4.3 using the \texttt{FTFP\_BERT\_HP}
physics list and a production range cut of 0.01~mm.
The G4NDL version 4.7.1 data library is used for high-precision
low-energy neutron transport and capture.

The reference array comprises six layers of $6\times6$
cylindrical GAGG crystals. Each crystal is 75~mm in diameter
and 150~mm long. For a density of $6.63~\mathrm{g\,cm^{-3}}$,
the 216 crystals have a combined mass of approximately
949~kg. The transverse gap between neighboring crystals is
3~mm, and the axial gap between layers is 150~mm to allow
space for the readout. The gaps are filled with air in the
simulation. Photodetectors, housings, and mechanical supports
are omitted. We use the response of this array for the
1~t reference yield in Sec.~\ref{sec:flux}, scaling only
the number of target nuclei. The same convention applies to
all masses below. Figure~\ref{fig:geometry} compares this block
with a planar array.

For the reference array we simulate $10^4$ interactions
per energy point at 0.5~MeV intervals up to 40~MeV,
starting at 2~MeV for \gd{157} and 1~MeV for \gd{160}.
From 42 to 80~MeV we simulate 2000 interactions per point
at 2~MeV intervals for each isotope. The two samples contain
$8.10\times10^5$ and $8.30\times10^5$ interactions,
respectively. Above 40~MeV we hold the conditional
distribution of $E_x$ fixed at its value at 40~MeV while
recalculating the electron kinematics and simulating particle
transport at each incident energy. This prescription assigns
most of the additional energy to the electron. It may
underestimate the contribution of highly excited states
and multineutron emission to the low-energy tail of the
response.

\subsection{Energy deposition and selection efficiency}
\label{sec:selection}

For each crystal $i$ we sum the energy deposits within
$1~\mu\mathrm{s}$ of the interaction to obtain $E_i$.
We then apply a threshold of 50~keV to each crystal and
form the event energy
\begin{equation}
 E_{\rm dep}=\sum_{i:\, E_i\geq 50\,{\rm keV}} E_i .
 \label{eq:edep}
\end{equation}
This sum includes energy deposited by neutron secondaries
within the same time window. A later neutron capture does
not contribute to the prompt energy. The time cut refers
to energy deposition in the material. Scintillation decay,
optical transport, and the electronics response are not
included in this definition.

Let $R_A(E_{\rm dep}|E_\nu)$ denote the probability density
of the event energy for isotope $A$, normalized over all
generated interactions at fixed $E_\nu$, including those
below threshold. The response for natural Gd is approximated by
\begin{eqnarray}
 R_{\rm nat}&=&(1-w_{\rm even})R_{157}
                + w_{\rm even}R_{160},\nonumber\\
 w_{\rm even}(E_\nu)&=&
 \frac{\sum_{A\,{\rm even}} f_A\,\sigma_A(E_\nu)}
      {\sum_{A\in{\cal I}} f_A\,\sigma_A(E_\nu)} .
 \label{eq:mixresponse}
\end{eqnarray}
The weight is the fraction of CC interactions on even-mass
isotopes at that energy. The selection efficiency is
\begin{equation}
 \epsilon(E_\nu)=
 {\rm Pr}(E_{\rm dep}>3~{\rm MeV}\mid E_\nu).
 \label{eq:efficiency}
\end{equation}
This probability is evaluated event by event before the
energies are binned.

Figure~\ref{fig:response}(a) shows a local decrease in
efficiency for \gd{160} between about 6 and 10~MeV.
In this interval a low-energy component is visible in
Fig.~\ref{fig:response}(d) below the 3~MeV threshold.
The feature is consistent with the opening of the neutron
emission channel in $^{160}\mathrm{Tb}^{*}$, for which
part of the excitation energy is spent on neutron separation.
The corresponding decrease is much smaller for \gd{157}.

Above about 12~MeV nearly all simulated interactions pass the
selection for either target. Nevertheless, the mean deposited
energy remains below the incident energy. For example, at
$E_\nu=40$~MeV, the mean for natural Gd is approximately
32~MeV [Fig.~\ref{fig:response}(b)]. Thus the efficiency
alone determines the acceptance of the deposited-energy cut at fixed
$E_\nu$, whereas a spectral analysis requires the full
distribution of deposited energies.

\subsection{Dependence on array geometry}
\label{sec:geometry}

A single layer of crystals provides access to all readout
channels from one side of the array. To quantify the effect
of removing the neighboring layers, we compare the reference
block with an $18\times12$ plane at fixed crystal mass and
transverse spacing [Figs.~\ref{fig:geometry}(a) and
\ref{fig:geometry}(b)]. Both geometries use the same integration time,
channel threshold, and event selection.
The comparison extends to $E_\nu=40$~MeV.

For the 2~MeV intervals shown in Fig.~\ref{fig:geometry}(c),
the largest efficiency losses in the plane occur near 5~MeV
for \gd{157} and 7~MeV for \gd{160}. Both are approximately
one percentage point or less. Above 12~MeV the differences
are typically below 0.2 percentage points. In contrast,
the mean deposited energy in the plane is systematically
lower by about 1--2\% over most of this range
[Fig.~\ref{fig:geometry}(d)]. Energy that escapes the
plane can therefore affect the spectral response even when
it has little effect on the number of events above threshold.
We retain the block as the reference geometry for the
subsequent analysis.

\subsection{Reconstructed energy and selected signal}
\label{sec:reco}

To predict the measured spectrum we interpolate the simulated
distributions in the energy loss $E_\nu-E_{\rm dep}$ between
neighboring incident energies. We assign zero acceptance outside
the simulated range for each isotope. We then smear the deposited
energy with a Gaussian of standard deviation
\begin{equation}
 \sigma_E=0.0202\,E_{\rm dep}+0.0120~{\rm MeV}.
 \label{eq:resolution}
\end{equation}
The coefficients are taken from the fit to the gamma-ray
energy resolution of Crystal \#4 in the PIKACHU Phase~1
experiment [Fig.~6(b) of Ref.~\cite{pikachuphase1}].
We extrapolate this empirical function beyond the calibration
range (up to 2.614~MeV) and use it as an effective resolution
model for the summed energy of the GAGG array.
We do not simulate the nonproportional light response measured
for electrons and photons in GAGG~\cite{npr}. In particular,
a cascade of low-energy photons and a single electron of the
same total energy need not produce identical light yields.
We leave the lowest deposited-energy bin (0--0.1~MeV) unsmeared.
The analysis accepts reconstructed energies $3\leq E_{\rm rec}<
100$~MeV in 2~MeV bins, with a final 1~MeV bin.
The distinction between a cut on $E_{\rm dep}$ in
Fig.~\ref{fig:response} and one on $E_{\rm rec}$ matters near
threshold.

Let $P_i(E_\nu)$ be the probability that an interaction
contributes to selected energy bin $i$, including smearing.
The signal expectation in a time interval $W$ is
\begin{equation}
 S_i(W)=N_{\rm Gd}\int_0^{80\,{\rm MeV}}
 P_i(E_\nu)\,\sigma_{\rm nat}(E_\nu) F_e(E_\nu;W)\,dE_\nu .
 \label{eq:fold}
\end{equation}
For the full Nakazato time series at 168~pc the selected yields
per ton are 418.5 for NO and 378.5 for IO. They correspond to
98.7\% and 98.5\% of the CC interactions. The mean incident
energies of the selected events are 23.90 and 23.04~MeV,
respectively, whereas their mean reconstructed energies are
19.14 and 18.44~MeV. Neither pair is the mean energy of the
incident fluence, since CC absorption preferentially samples
the higher energies.

\subsection{Comparison with the PIKACHU background}
\label{sec:background}

\begin{figure*}[t]
\centering
\includegraphics[width=\textwidth]{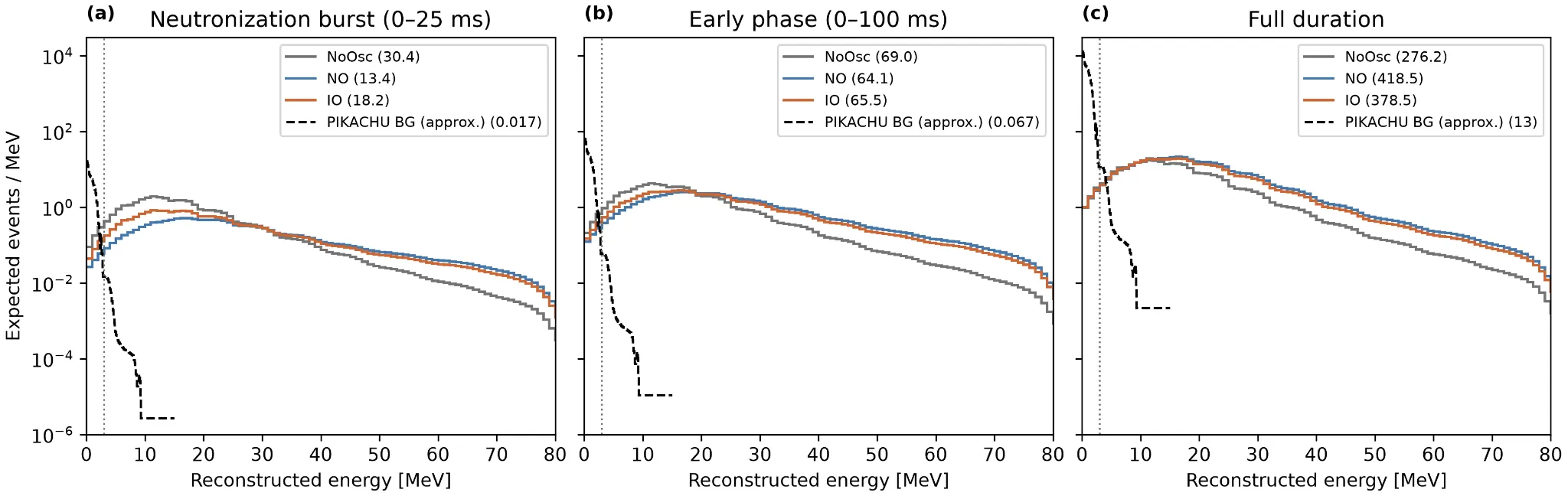}
\caption{Expected reconstructed-energy spectra for the
Nakazato $20\,M_\odot$ model at 168~pc in 1~t of GAGG,
compared with the approximate PIKACHU background.
Panels (a) and (b) correspond to the propagation-corrected
0--25 and 0--100~ms intervals, respectively, and (c) to
the full available record ($-0.05$ to 20~s in native time).
Signal colors follow Fig.~\ref{fig:fluence}.
The black dashed curves show the background template scaled
by mass and exposure, and are drawn only over its available
energy range. Vertical dotted lines indicate the analysis
threshold of 3~MeV. The spectra are shown before this cut,
while the numbers in parentheses give the expected counts
above it (up to 100~MeV for the signal and 15~MeV for the
background template).}
\label{fig:signalbg}
\end{figure*}

To estimate the scale of steady backgrounds, we use an
approximate spectrum based on the $\beta/\gamma$ spectrum
of Crystal~\#4 reported by PIKACHU~\cite{pikachubg}.
The reference mass is 2.436~kg and the adopted exposure
time is 5226~h. The template is a visual approximation
rather than the original measured bin counts. We scale
its normalization in proportion to the target mass and
observation time, assuming a stationary rate per unit mass.
The template covers reconstructed energies up to 15~MeV;
we do not extrapolate its shape beyond that range.
In particular, the absence of a plotted curve at higher
energies does not establish the absence of background there.

Figure~\ref{fig:signalbg} compares this estimate with the
folded signal for the three time windows. In the first
25~ms the NO and IO signal expectations are 13.4 and
18.2 events per ton, compared with 0.017 background events
above 3~MeV. In the first 100~ms the corresponding counts
are 64.1 and 65.5, with 0.067 background events. Thus the
expected steady background is approximately $0.1\%$ of the
early signal in this benchmark. For the full 20.05~s record,
the background estimate increases to 13.4 events, about
3--4\% of the NO or IO signal, and is concentrated at low
reconstructed energies. This comparison is conditional on
the assumed scaling of the PIKACHU template. It is not a
prediction of the complete background of a ton-scale detector;
changes in shielding, detector construction, or coincident
neutrino interactions require separate evaluation.

\section{Reconstructing the time-integrated fluence}
\label{sec:spectrum}

\subsection{Observables and estimator}

We seek the number fluence $\Phi$, mean energy $\bar E_\nu$,
and a measure of spectral width at Earth. Model-independent
spectral retrieval has also been studied using combinations
of detectors~\cite{retrieval}. Here we estimate the single
electron-neutrino spectrum to which Gd absorption is sensitive.
Define
\begin{align}
 I_k &= \int_{5\,{\rm MeV}}^{80\,{\rm MeV}} E_\nu^k
                  F_e(E_\nu)\,dE_\nu,\qquad \Phi=I_0,\\
 \bar E_\nu &= I_1/I_0,\qquad
 \alpha_{\rm eff}=\frac{\bar E_\nu^2}{I_2/I_0-\bar E_\nu^2}-1 .
 \label{eq:moments}
\end{align}
For a gamma distribution integrated over all energies this
last expression returns the pinching parameter. Here it
describes the width of a truncated, time-integrated spectrum.
The 5~MeV lower limit applies to the reported moments only.
It reduces sensitivity to poorly constrained incident energies
near the detector threshold.

\begin{figure*}[t]
\centering
\includegraphics[width=.85\textwidth]{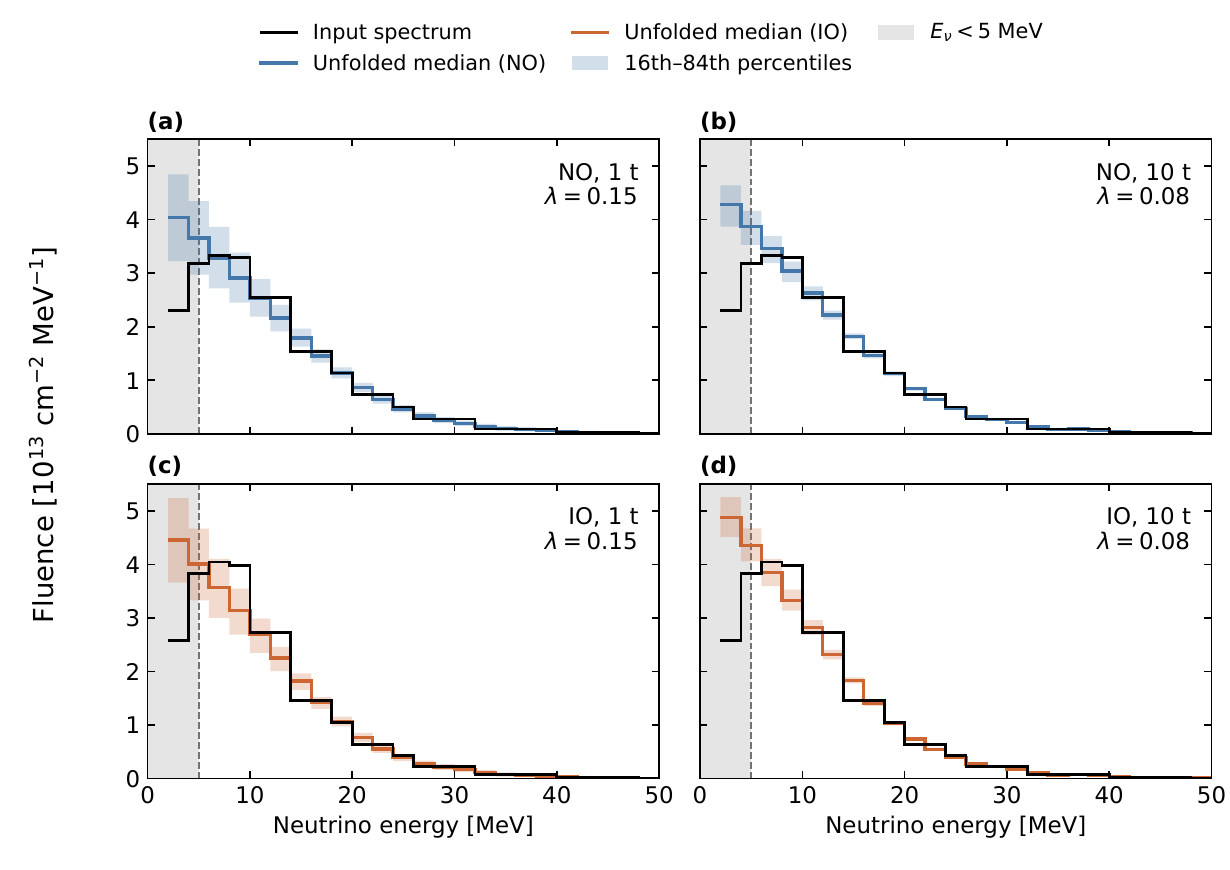}
\caption{Reconstruction of the time-integrated \nue{} fluence
at 168~pc from simulated Nakazato signals. The columns show
1 and 10~t and the rows show NO and IO. Black steps give the
input fluence averaged over each incident-energy bin. Colored
steps and bands show the median and central 68\% of the
reconstructed values separately in each bin. The bands describe
statistical scatter and do not include cross-section variations.
The shaded low-energy region is excluded from the moments.
The plot stops at 50~MeV and the analysis extends to 80~MeV.}
\label{fig:unfold}
\end{figure*}

We generate Poisson counts from Eq.~(\ref{eq:fold}) using
the original spectra projected onto the fine integration grid.
For the fit we instead approximate the fluence density as
constant within each 2~MeV interval of incident energy.
Let $x_j$ denote the integrated fluence in interval $j$ in units
of $10^{14}~{\rm cm}^{-2}$, and let $A_{ij}$ be the expected
number in measured bin $i$ for unit fluence in $j$ in these
units. The interval 0--2~MeV has negligible selected response
and is dropped, leaving 39 fitted values. We integrate the
part of the 4--6~MeV bin above 5~MeV using the same
piecewise constant approximation.

For counts $n_i$ and predictions $\mu_i$ we define the
Poisson deviance
\begin{equation}
 {\cal D}(n,\mu)=2\sum_i\left[\mu_i-n_i+
 n_i\ln(n_i/\mu_i)\right],
 \label{eq:dev}
\end{equation}
where the logarithmic term vanishes for $n_i=0$. We minimize
\begin{equation}
 {\cal D}(n,Ax)+(\lambda s)^2\|D_2 x\|_2^2,
 \qquad x_j\geq0 ,
 \label{eq:unfold}
\end{equation}
where $D_2$ takes second differences of consecutive active bins.
The penalty suppresses bin-to-bin oscillations that produce
little change in the measured spectrum. To specify its scale,
let $N=\sum_i n_i$ and let $r_i$ be the normalized measured
spectrum for equal fluence in each active bin. We take $s$
to be the largest singular value of the matrix with elements
$A_{ij}/\sqrt{\max(Nr_i,1)}$. This convention uses the observed
total count and a fixed reference shape.

We select one $\lambda$ per mass using simulated Nakazato
spectra. We scan 14 values from 0.001 to 0.30 and minimize
the larger of the NO and IO root-mean-square errors (RMSEs)
on $\bar E_\nu$, requiring convergence for both samples.
The choices are 0.15, 0.10, 0.08, and 0.08 for 1, 3, 5, and
10~t, respectively. We hold these values fixed in a separate
set of cross-section tests. The unfolding uses no ordering
label, but the tuning criterion depends on the benchmark
spectra. We use signal-only simulations in this section to
isolate reconstruction and cross-section effects.

OpenAI's ChatGPT was used to assist in the development and
verification of the numerical analysis scripts for this study.
The author reviewed the implementation and assessed the
numerical results.

Figure~\ref{fig:unfold} shows why a small statistical spread
need not imply an accurate reconstruction. For NO at 1~t,
the median fluence density in the 2--4~MeV bin is
$4.0\times10^{13}~{\rm cm}^{-2}\,{\rm MeV}^{-1}$, compared
with an input of $2.3\times10^{13}$ in the same units.
The small cross section and the energy cut leave this bin
sensitive to the smoothness penalty. Even above the reporting
cut the first few bins depend on one another. The uncertainty
on a moment must therefore be evaluated from the reconstructed
spectra of individual experiments.

\begin{figure*}[t]
\centering
\includegraphics[width=.98\textwidth]{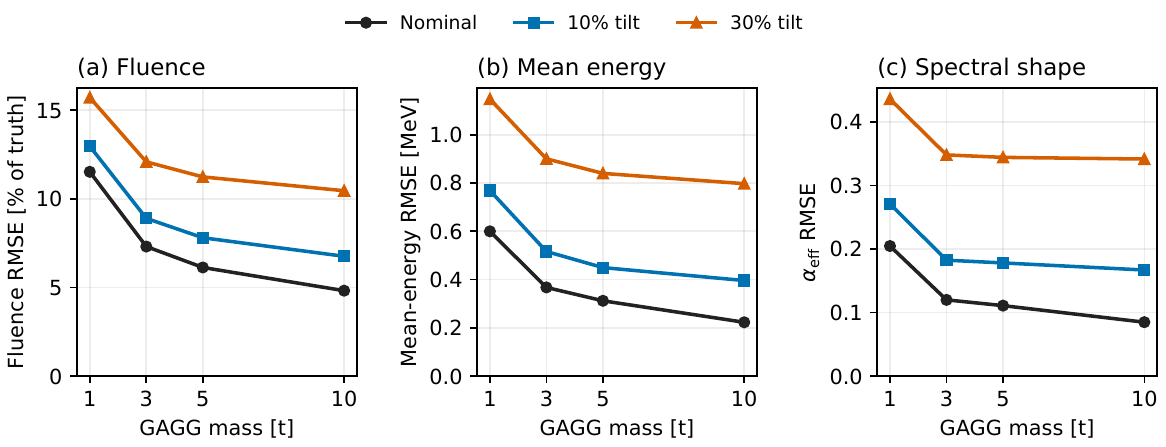}
\caption{Root-mean-square errors for the reconstructed
(a) number fluence relative to its input value, (b) mean energy,
and (c) effective width parameter over 5--80~MeV. Each point
is the largest RMSE among the two orderings and, for each
nonzero tilt, both signs of the distortion in Eq.~(\ref{eq:tilt}).
The response used for unfolding is nominal throughout.
Each generating configuration uses 1000 Poisson experiments.
Lines connect the simulated masses.}
\label{fig:rmse}
\end{figure*}

\subsection{Dependence on the CC cross section}
\label{sec:tilt}

A constant rescaling of the cross section can be absorbed
exactly by an inverse rescaling of the incident fluence
in Eq.~(\ref{eq:fold}). An energy-dependent change can also
mimic a change in spectral width or mean energy. This problem
has been studied for supernova neutrino absorption on
argon~\cite{dunexsec}. To quantify it for the Gd response,
we replace the nominal cross section in the simulated signal by
\begin{equation}
 \sigma_\beta(E_\nu)=\sigma_{\rm nat}(E_\nu)
 \exp\!\left[\beta\,\frac{E_\nu-20~{\rm MeV}}{20~{\rm MeV}}\right].
 \label{eq:tilt}
\end{equation}
The multiplier is common to the two isotope groups. For a
tilt labeled $\delta$ we set $\beta=\pm\ln(1+\delta)$,
giving factors $1+\delta$ and $1/(1+\delta)$ at 40~MeV.
Thus a 30\% tilt gives either 1.30 or 0.769 at that energy.
These choices test a specified change of shape. They do not
define a theoretical uncertainty band, and the conditional
distribution of the reaction products is held fixed.

For each ordering and mass we generate 1000 experiments per
scenario, using the same uniform random numbers in the inverse
Poisson distribution for the nominal and distorted signals.
All are unfolded with $\beta=0$. For each quantity $u$ we
compute $[\sum_k(\hat u_k-u_{\rm true})^2/N_{\rm exp}]^{1/2}$
over experiments before taking the maximum over scenarios.
This procedure retains biases from regularization and finite
binning as well as those induced by the tilt.

The input means for NO and IO are 13.61 and 12.72~MeV,
with $\alpha_{\rm eff}=2.17$ and 2.20. For nominal cross
sections at 1~t the larger RMSE on the mean is 0.60~MeV.
For IO, a bias of $+0.38$~MeV accounts for a substantial
part of this error, with a standard deviation of 0.46~MeV.
At 10~t the larger nominal RMSE falls to 0.22~MeV
[Fig.~\ref{fig:rmse}(b)]. A 10\% tilt raises it to 0.40~MeV,
and a 30\% tilt to 0.80~MeV. In the latter case the IO
sample with positive tilt has a bias of $+0.77$~MeV and
a standard deviation of only 0.22~MeV. Additional events
then constrain a systematically displaced spectrum.

For 10~t the largest RMSE on $\alpha_{\rm eff}$ increases
from 0.085 to 0.167 and 0.342 for the same sequence of
tests. The corresponding relative fluence RMSEs are 4.8\%,
6.8\%, and 10.5\%. These fluence errors are conditional on
the adopted cross-section normalization. A separate uncertainty
in that normalization would carry directly into the inferred
absolute fluence.

\begin{table}[t]
\caption{Maximum absolute shifts from nominal unfolding for
the full Nakazato signal at 1~t and 168~pc. We unfold expected
signal counts without Poisson fluctuations using the nominal
response. Each entry is maximized separately over NO, IO and
both directions of the indicated variation. The fluence shift is
given as a percentage of the input number fluence. All moments
refer to 5--80~MeV.}
\label{tab:shifts}
\begin{ruledtabular}
\begin{tabular}{lccc}
CC variation & $|\Delta F|/F_{\rm true}$ & $|\Delta\bar E|$ & $|\Delta\alpha_{\rm eff}|$\\
 & (\%) & (MeV) & \\
\hline
Normalization & 29.40 & $<0.001$ & $<0.001$\\
30\% tilt & 6.58 & 0.716 & 0.326\\
Odd/even weights & 9.96 & 0.224 & 0.046\\
High-energy tail & 0.13 & 0.052 & 0.106\\
\end{tabular}
\end{ruledtabular}
\end{table}

To isolate the effect of each cross-section change, we
compare reconstructions of expected counts in
Table~\ref{tab:shifts}. A common factor of 0.70 or 1.30
changes the inferred fluence while leaving its normalized
moments nearly unchanged. For the odd/even test we multiply
the odd-mass contribution by $\sqrt{1.30}$ and the even-mass
contribution by its reciprocal, then interchange the factors.
This changes the fluence more than the 30\% tilt does, but
has a smaller effect on the mean energy.

For the high-energy test the multiplier is unity up to
40~MeV and varies linearly to 0.5 or 1.5 at 80~MeV.
Only 6.8\% (NO) or 6.0\% (IO) of selected events have
incident energies above 40~MeV. The small effect on the
mean contrasts with the shift of up to 0.106 in
$\alpha_{\rm eff}$, which depends on the second moment.
These separate tests carry no assigned probabilities.

\begin{figure*}[t]
\centering
\includegraphics[width=.745\textwidth]{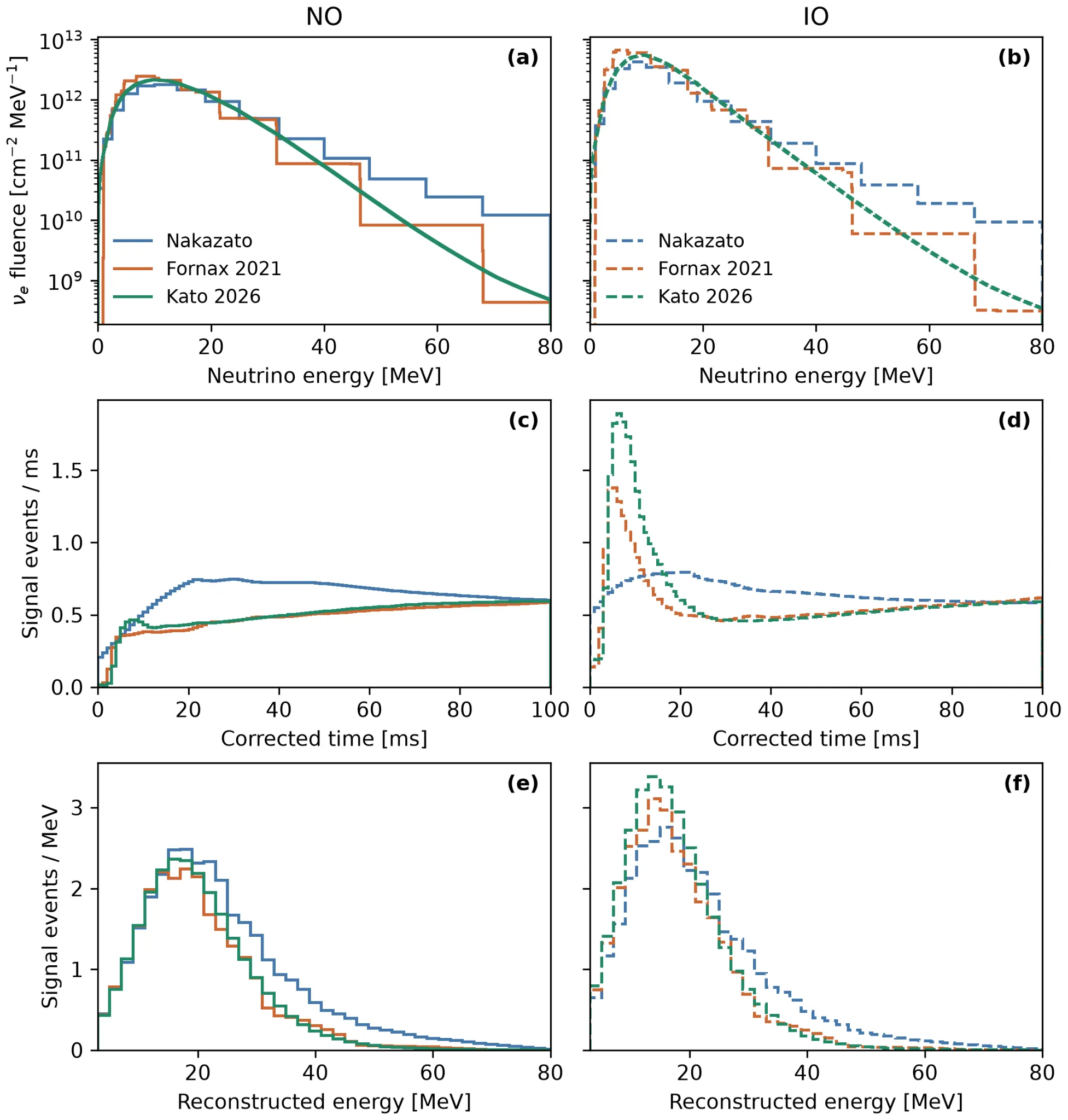}
\caption{First 100~ms of the three $20\,M_\odot$ models
at 168~pc for NO (left) and IO (right).
(a),(b) Electron-neutrino fluence at Earth.
(c),(d) Selected CC signal per millisecond in 1~t of GAGG,
with the propagation corrections in Table~\ref{tab:early}.
(e),(f) Corresponding reconstructed-energy spectra.
The last two rows are projections of the joint distributions
used in the fit and exclude background.}
\label{fig:early}
\end{figure*}

\section{Mass ordering from the early signal}
\label{sec:ordering}

\begin{figure*}[t]
\centering
\includegraphics[width=.97\textwidth]{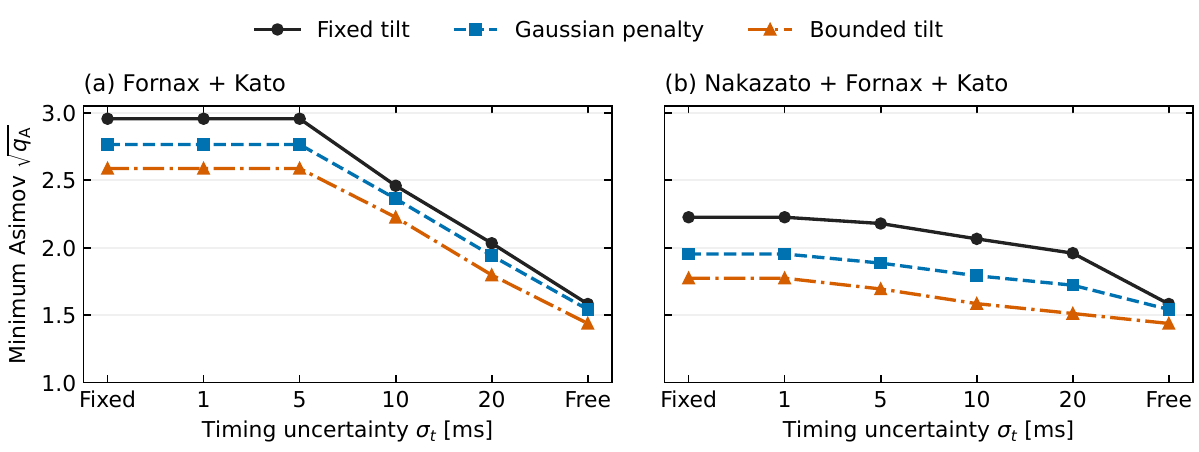}
\caption{Smallest Asimov separation at 1~t and 168~pc
for the nominal input cross section. Each point minimizes
over generating models and both orderings within
(a) Fornax and Kato or (b) all three models. Each ordering
fit has its own free normalization. Curves compare a fixed
nominal cross section, a Gaussian penalty on the tilt, and
a tilt bounded only by $|\beta|\leq\ln 1.30$.
The horizontal positions label distinct timing assumptions.}
\label{fig:asimov}
\end{figure*}

\subsection{Time and energy distributions}

The first 100~ms provide a different test of flavor conversion.
Figure~\ref{fig:early} shows that, for IO, the Fornax and Kato
signals have a pronounced peak in the first 10~ms. For NO,
the smaller survival probability suppresses this feature and
the subsequent rise of the heavy-lepton luminosity is more
apparent. The Nakazato calculation gives a broader IO peak
and a harder reconstructed spectrum. For this model the
difference in selected totals is only 1.4 events per ton
(Table~\ref{tab:early}), smaller than the Poisson fluctuation
of either total. Yet the distributions of those events within
the window differ.

\begin{table}[t]
\caption{Selected signal in 1~t at 168~pc. The time correction
$d_m$ is subtracted from the tabulated time. $N_{25}$ and
$N_{100}$ are nominal expected counts in the first 25 and
100~ms. The last two columns give $R=N_{25}/N_{100}$ in
percent for the nominal cross section and its range under
the tilt scan at fixed timing. Ratios use unrounded counts.}
\label{tab:early}
\begin{ruledtabular}
\begin{tabular}{lcrrrrr}
Model & $d_m$ (ms) & Order & $N_{25}$ & $N_{100}$ & $R$ & Tilt range\\
\hline
Nakazato & 26.7 & NO & 13.45 & 64.10 & 20.98 & 20.77--21.34\\
 & & IO & 18.21 & 65.49 & 27.81 & 27.39--28.30\\
Fornax & 33.4 & NO & 8.56 & 48.13 & 17.79 & 17.72--17.90\\
 & & IO & 17.96 & 57.99 & 30.97 & 30.11--31.75\\
Kato & 0 & NO & 9.17 & 49.79 & 18.41 & 18.41--18.47\\
 & & IO & 23.49 & 62.50 & 37.59 & 36.85--38.26\\
\end{tabular}
\end{ruledtabular}
\end{table}

The fraction $R=N_{25}/N_{100}$ illustrates where the
ordering information resides. For Nakazato, nearly equal
100~ms totals correspond to early fractions of 21.0\% for
NO and 27.8\% for IO. A common signal normalization cancels
in $R$. A cross-section tilt can still change $R$ because
the spectrum evolves within the first 100~ms. Scanning
101 equally spaced values of $\beta$ between $-\ln 1.30$
and $+\ln 1.30$ in Eq.~(\ref{eq:tilt}), we find a gap of
6.05 percentage points between the lowest IO fraction and
the highest NO fraction across the three models.

The fraction is more sensitive to the placement of the
windows. We shift their common start in 1~ms steps, keeping
both durations fixed and allowing the shift and tilt to
vary independently between hypotheses. For shifts within
$\pm1$~ms the gap falls to 4.89 percentage points. Within
$\pm5$~ms the ranges overlap by 0.14 percentage points.
These are ranges of expected signal fractions before
counting fluctuations. The shift bounds in this check
differ from the external timing uncertainties used below.

To retain the time structure within each interval and its
energy dependence, we fit event time and reconstructed
energy jointly.
Our primary comparison includes all three models as possible
sources and as fit templates under each ordering. We also
show results for the Fornax and Kato pair to quantify the
effect of including the broader Nakazato signal. In this
comparison the set changes on both the generation and fit
sides. Consequently a change in the minimum performance can
reflect either a newly included difficult signal or a closer
alternative fit.

\begin{figure*}[t]
\centering
\includegraphics[width=.93\textwidth]{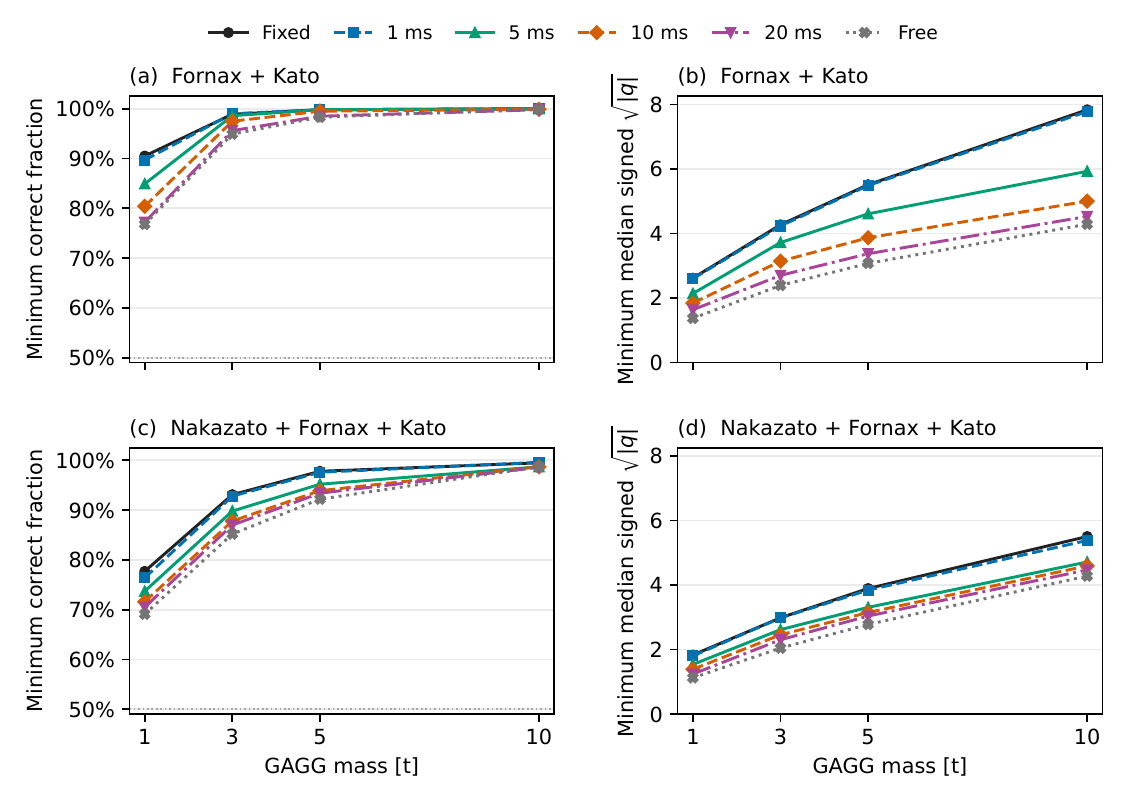}
\caption{Ordering selection at 168~pc with a free signal
normalization and bounded CC tilt. Panels (a),(c) show the
minimum fraction favoring the correct ordering and (b),(d)
the minimum median of the signed square root in Eq.~(\ref{eq:q}).
The upper panels use the Fornax and Kato models, the lower
panels all three. Each minimum includes both orderings and
the three injected tilts. Each input has 1000 experiments.
Line styles denote the external timing uncertainty. The dotted
horizontal line in the left panels marks 50\%.}
\label{fig:toys}
\end{figure*}

\subsection{Likelihood and timing information}

We use 100 bins of 1~ms and the energy bins of
Sec.~\ref{sec:reco}. For each ordering $h$, emission model
$m$, time offset $t_0$, and tilt $\beta$, we obtain the
selected signal by evaluating Eq.~(\ref{eq:fold}) in each
time bin with Eq.~(\ref{eq:tilt}). A bin edge $t$ is
evaluated at $t+d_m-t_0$ in the original table. We normalize
each resulting template $s_{ik}$ to unit sum over energy
bins $i$ and time bins $k$. The fitted expectation is
\begin{equation}
 \mu_{ik}=a\,s_{ik}(h,m,t_0,\beta)+b_{ik},\qquad a\geq0 .
 \label{eq:template}
\end{equation}
We fit the total signal count $a$ independently under each
hypothesis. With only one counting bin the two hypotheses
would then give identical best fits. All discrimination here
comes from the distribution of events in time and energy. This removes the need to assume a source luminosity
or distance in comparing shapes. The number of events generated
in an experiment still depends on both.

For $b_{ik}$ we use the stationary PIKACHU-based template
introduced in Sec.~\ref{sec:background}, scaled to the
detector mass and the 1~ms bin duration. It contributes
0.067 event per ton in the full 100~ms window above the
analysis threshold. We set the template to zero above
15~MeV and hold its normalization fixed in the fit.
This is an assumed background model, not a constraint on
all backgrounds of a future array.

We minimize the penalized deviance for each ordering,
\begin{equation}
 L_h=\min_{m,a,t_0,\beta}
 \left\{ {\cal D}(n,\mu)+C_t(t_0)+C_\beta(\beta)\right\},
 \label{eq:profile}
\end{equation}
where Eq.~(\ref{eq:dev}) now sums over both indices.
For a timing measurement $\hat t$ with standard deviation
$\sigma_t$, $C_t=(t_0-\hat t)^2/\sigma_t^2$. We consider
$\sigma_t=1$, 5, 10, and 20~ms, exact timing ($t_0=0$),
and unconstrained timing ($C_t=0$). The scan covers $-99$
to $+40$~ms in 1~ms steps within the available source
records. We keep the data window fixed at the true first
100~ms for all simulations. Thus the unconstrained case tests
the fit without an auxiliary clock, conditional on having
recorded the chosen interval. It does not simulate a trigger
or a search for an unknown burst in a continuous stream.

For the main analysis we profile $\beta$ at nine equally
spaced points between $-B$ and $B$, with $B=\ln 1.30$ and
$C_\beta=0$ inside this range. We compare this bounded fit
with $\beta=0$ and with a penalty $C_\beta=(\beta/B)^2$ on
the same grid. The latter illustrates the effect of favoring
the nominal cross section. The width is a test parameter.

\subsection{Expected separation}

For a simulated ordering $h$ and the opposite ordering $h'$,
we report
\begin{equation}
 q=L_{h'}-L_h,\qquad z=\operatorname{sgn}(q)\sqrt{|q|}.
 \label{eq:q}
\end{equation}
A positive value favors the generating ordering. We first
replace each count by its expectation and set $\hat t=0$,
giving the Asimov statistic $q_{\rm A}$~\cite{asimov}.
For nominal input cross sections the generating model is in
the fit and the minimum deviance under the true ordering
vanishes up to numerical precision. The resulting
$\sqrt{q_{\rm A}}$ measures the mismatch with the closest
opposite-ordering template. The hypotheses are discrete
and the fitted models can switch. We do not interpret this
quantity as a Gaussian significance~\cite{blennow}.

With exact timing and a bounded tilt the minimum
$\sqrt{q_{\rm A}}$ at 1~t falls from 2.59 for the model
pair to 1.77 for all three models [Fig.~\ref{fig:asimov}].
The minimizing input changes from Fornax NO to Nakazato NO.
With no timing constraint, Fornax NO gives the minimum
of 1.44 in both sets. The reduction from fixing the time
to fitting it freely therefore depends on which input is
most difficult to distinguish. For all three models and
free timing, fixing the tilt raises the minimum only from
1.44 to 1.58. The timing and cross-section assumptions
cannot in general be assigned independent reductions in
separation.

\subsection{Ordering selection in Poisson experiments}
\label{sec:toys}

For each mass, model, ordering, and injected $\beta\in
\{-B,0,B\}$ we generate 1000 Poisson experiments with
$t_0=0$ at the reference distance. For a finite timing
uncertainty we also draw $\hat t$ from a Gaussian with
mean zero and width $\sigma_t$. The same count realization
is used across fit settings. We calculate the fraction with
$q>10^{-9}$, treating numerical ties as unsuccessful, and
the median of $z$ for each input. We then take the minimum
of each statistic separately over the inputs. These are
minima over a finite collection of 18 configurations for
the full set and 12 for the pair. We assign no prior
probabilities to these configurations.

Figure~\ref{fig:toys} shows the
benefit of increasing the sample. With free timing, the minimum
correct fraction for all three models rises from 69.1\% to
92.2\% between 1 and 5~t. For the two-model comparison it
rises from 76.8\% to 98.3\%. The equality of the free-time
Asimov minima for nominal inputs in Fig.~\ref{fig:asimov}
therefore does not carry over to correct fractions when
statistical fluctuations and distorted inputs are included.

\begin{table*}[t]
\caption{Performance at 168~pc. Left group: largest RMSE over
the two orderings and, where applicable, both tilt directions
for signal-only unfolding of the full Nakazato record (5--80~MeV
moments). Fluence and width use nominal cross sections.
Right group: minimum correct fraction for exact, 5~ms and
unconstrained timing, and minimum median $z$ for unconstrained
timing, from the first 100~ms with background and a bounded tilt
fit. Each minimum is taken independently over the three models,
two orderings and three injected tilts.}
\label{tab:ordering}
\begin{ruledtabular}
\begin{tabular}{cccccccccc}
 & \multicolumn{5}{c}{Spectral reconstruction (maximum RMSE)}
 & \multicolumn{4}{c}{Ordering selection (minimum performance)}\\
\cline{2-6}\cline{7-10}
Mass & Fluence & $\alpha_{\rm eff}$ & \multicolumn{3}{c}{Mean energy (MeV)}
 & \multicolumn{3}{c}{Correct fraction (\%)} & Median $z$\\
\cline{4-6}\cline{7-9}
(t) & (\%) & & Nominal & 10\% tilt & 30\% tilt & Fixed & 5~ms & Free & Free\\
\hline
1 & 11.5 & 0.205 & 0.600 & 0.769 & 1.148 & 77.7 & 73.7 & 69.1 & 1.13\\
3 & 7.3 & 0.120 & 0.367 & 0.516 & 0.900 & 93.1 & 89.8 & 85.2 & 2.05\\
5 & 6.1 & 0.111 & 0.312 & 0.450 & 0.840 & 97.8 & 95.2 & 92.2 & 2.78\\
10 & 4.8 & 0.085 & 0.223 & 0.396 & 0.797 & 99.5 & 98.7 & 98.7 & 4.28\\
\end{tabular}
\end{ruledtabular}
\end{table*}

At 10~t with free timing, the smallest correct fraction
(987 out of 1000) and the smallest median $z$ (4.28)
both occur for Nakazato NO with the downward tilt.
At 1~t the minima occur for different inputs: Nakazato IO
with the upward tilt for the correct fraction and Nakazato NO
with the downward tilt for the median $z$. For a specified
input with success probability $p_{\rm c}$ the binomial
standard error is $\sqrt{p_{\rm c}(1-p_{\rm c})/1000}$,
about 1.5 percentage points at 69.1\% and 0.4 at 98.7\%.
These are pointwise estimates. Taking the smallest of
several noisy estimates can lower the reported fraction.
Differences of a few tenths of a percentage point between
neighboring timing assumptions should be interpreted accordingly.

The fit ranges also matter. For the inputs giving the minimum
correct fraction at 1 and 10~t with free timing, the
opposite-ordering fit reaches a time boundary in 6.8\% and
1.3\% of experiments, respectively. Other inputs are more
sensitive to the scan range. For Kato IO at 10~t with the
upward tilt the corresponding fraction is 65.2\%. For the same Kato input the opposite-ordering fit reaches
a tilt endpoint in 99.6\% of experiments.
The results thus refer specifically to the stated
parameter ranges.

\section{Discussion}
\label{sec:discussion}

Table~\ref{tab:ordering} summarizes how the two measurements
benefit from additional mass. From 1 to 10~t the nominal
mean-energy RMSE decreases by a factor of 2.7. With the
30\% tilt the improvement is only a factor of 1.4.
Over the same mass range the minimum correct fraction
with free timing rises from 69.1\% to 98.7\% when the fit
allows for the tilt.

The two measurements place different demands on the nuclear
physics. In a time-integrated spectrum, a smooth distortion
of the cross section is difficult to separate from a change
in the incident fluence. In the ideal limit of an unrestricted
spectrum and known conditional response, replacing $F_e$ by
$F_e\sigma_\beta/\sigma_{\rm nat}$ wherever the cross section
is nonzero reproduces the distorted prediction exactly.
This explains why an apparently well determined energy
spectrum can have biased moments. For ordering selection, in
contrast, a single cross section must account for every
millisecond of the signal. At a fixed incident energy it
cannot change the relative population of two time intervals.
Energy migration mixes incident energies and weakens this
cancellation, which is one reason to use the joint distribution.

The numerical results apply to the Gd absorption component.
The high selection efficiency in Fig.~\ref{fig:response}
does not imply that a sample above 3~MeV would be pure.
Neutral-current excitations, other charged-current channels,
interactions on the other elements in GAGG, and neutrino--electron
scattering could contribute in coincidence with the burst.
These components are absent from the likelihood. Even a
steady background requires different treatment for the
two measurements. As shown in Fig.~\ref{fig:signalbg}, the PIKACHU-based
estimate gives about 13 background events per ton over
the full 20.05~s record, concentrated at low reconstructed
energies. Its impact on the reconstructed fluence may
therefore be greater than its fraction of the total sample
suggests. The signal-only unfolding errors do not account
for this effect or for uncertainty in background subtraction.

The response calculation uses representative nuclei and
a modeled distribution of daughter excitations. The tilt
tests vary the inclusive rate at fixed incident energy
while keeping the energy migration unchanged. They cannot
bound shifts due to neutron multiplicities, nuclear branching
ratios, or the treatment of energy transfer. Measurements
of electron and photon energy deposition in an assembled
array would help constrain the detector contribution.
Independent information on differential Gd absorption and
the accompanying neutron emission would be especially useful
for interpreting a measurement of the spectral width.

The early analysis is also conditional on adiabatic flavor
conversion and on a limited set of emission histories. In
particular, all simulated sources have a corresponding fit
template. A signal from an unrepresented progenitor or with
additional flavor conversion could change the ordering
preference. Recent simulations including fast flavor conversion
illustrate its potential impact on the emitted neutrino signal~\cite{fastflavor}. A larger array improves discrimination between
the templates in this study, but does not remove this
dependence. The time and energy distributions beyond the first 100~ms
may provide additional constraints on the supernova emission models, potentially improving the mass ordering sensitivity through a joint analysis of the early and late neutrino signals.
Increasing the distance at fixed mass reduces the signal as $D^{-2}$ without reducing the steady background. The results at 168~pc should not be extrapolated to a typical Galactic distance at fixed mass.

\section{Conclusions}
\label{sec:conclusions}

For a supernova at 168~pc, a ton of GAGG would yield
48.1--65.5 selected Gd absorption events in the first 100~ms across the three models and two orderings considered here.
The assumed PIKACHU-based steady background is only 0.067~event per ton in 100~ms. Over the full Nakazato emission history the sample increases to about 400 events per ton. With the nominal response,
the mean energy of the incident electron neutrinos between
5 and 80~MeV can be recovered in signal-only experiments
with an RMSE of at most 0.60~MeV at 1~t and 0.22~MeV at
10~t. The increase to 0.80~MeV at 10~t in the 30\% tilt
test illustrates the value of constraining the energy
dependence of the Gd cross section.

The early time and energy distributions retain ordering
information even when their integrals are similar. With
free normalization, a bounded cross-section tilt, and no
external timing constraint, the least favorable tested
configuration gives a correct fraction of 69.1\% at 1~t
and 92.2\% at 5~t. The 1~t benchmark is therefore more
promising for measuring the electron-neutrino spectrum than
for making a stand-alone ordering decision. Larger exposures
motivate a study with a broader set of emission histories
and a complete model of the selected event sample.

\begin{acknowledgments}
The author thanks Ken'ichiro Nakazato, David Vartanyan,
and Chinami Kato for clarifying the time and flavor
conventions of the public supernova spectra.
The GAGG detector development and background measurements
of the PIKACHU project on which this study builds were
supported in part by JSPS KAKENHI Grant Number JP23K25892.
The author also used ChatGPT to assist in drafting and
revising the manuscript.
\end{acknowledgments}

\section*{Data availability}
The supernova spectra are available from the Nakazato
database~\cite{nakazato}, the Princeton archive~\cite{fornaxdata},
and the Kato release~\cite{katodata}. We used the Nakazato
files \texttt{spectob2000.data.gz} and \texttt{intp2002.data.gz},
the Fornax file \texttt{lum\_spec\_20M\_r10000\_dat.h5},
and the Kato \texttt{HOSHI\_20M} data. The nuclear input
curves are given in Refs.~\cite{even,odd}. The detector
response and pseudoexperiments were generated for this study.
The simulated detector response matrices, numerical results,
and analysis scripts are available from the author upon
reasonable request.

\end{document}